\documentclass[%
reprint,
superscriptaddress,
nofootinbib,
nobibnotes,
noeprint,
amsmath,amssymb,
aps,
longbibliography
]{revtex4-2}

\usepackage{graphicx}
\usepackage{dcolumn}
\usepackage{bm}
\usepackage{hyperref}

\usepackage[separate-uncertainty = true,multi-part-units=single,per-mode=symbol]{siunitx}

\usepackage{upgreek}

\usepackage{subfigure}
\usepackage{float}
\usepackage[format=plain]{caption}
\usepackage{orcidlink}
\usepackage{listings}
\usepackage{xcolor}

\usepackage{xcolor}
\usepackage{color,soul} 
\usepackage{braket}

\graphicspath{{figures/}}

\begin{document}
\setlength{\parskip}{2ex}
\preprint{APS/123-QED}

\title{
Diffraction effects in a light-pulse atom interferometer
}

\author{Bryony Lanigan\orcidlink{0009-0009-7292-4185}}\altaffiliation{Present address: Physikalisches Institut, Universität Heidelberg, Im Neuenheimer Feld 226, 69120 Heidelberg, Germany.}

\author{Guanchen Peng\orcidlink{0009-0009-9583-3489}}
\author{R. Shah\orcidlink{0000-0002-7884-1534}}
\author{A. Kaushik\orcidlink{0000-0002-6046-9930}}
\author{J. Lim\orcidlink{0000-0002-1803-4642}}
\author{E. A. Hinds\orcidlink{0000-0002-0824-9834}}
\author{B. E. Sauer\orcidlink{0000-0002-3286-4853}}

\affiliation{Centre for Cold Matter, Blackett Laboratory, Imperial College London,  Prince Consort Road, London SW7 2AZ, United Kingdom.}
\date{\today}

\begin{abstract}
We simulate the diffraction of laser beams by apertures in an atom interferometer designed to search for evidence of scalar-field dark energy. Since neither the far-field Fraunhofer nor the near-field Fresnel approximation adequately describes the diffraction in our experimental geometry, we numerically calculate the diffraction beyond the paraxial approximation. Through the calculated atomic trajectories, we show that wavefront aberrations and inhomogeneous AC Stark shifts introduce systematic shifts in the interferometer phase. These simulations agree with our experimentally observed effects, demonstrating the importance of accurately modeling diffraction in atom interferometers. The results and simulation method are also relevant to other atom-interferometer applications, including probing near-surface physics, gravitational-wave detection, and inertial navigation.
\end{abstract}

\maketitle
\section{Introduction}
Atom interferometers make sensitive accelerometers, with applications ranging from high-precision measurements of fundamental constants \cite{fixler2007,rosi2014,Bouchendira2011,Parker2018,Morel2020,clade2006} and searches for novel physics beyond the standard model \cite{burrage2015, hamilton2015chameleon,sabulsky2019,xu2019,Schlippert2014,Zhou2015,Zhang2023,Overstreet2022,Badurina2020Short, Abe2021Short} to  industrial applications such as gravity mapping \cite{Stray2022,Li2023gravimeter,menoret2018,Wu2019} and inertial navigation \cite{dickerson2013multiaxis,d’ArmagnacdeCastanet2024,Geiger2011,Cheiney2018,Templier2022}. In a light-pulse atom interferometer (LPAI), precisely timed laser pulses are used to split an atomic wavepacket coherently into two arms. These then propagate on distinct trajectories before being recombined to obtain interference fringes, which depend on the accumulated phase difference between the arms. This difference in phase is subject to a number of systematic errors, many of which can be minimised through operation protocols \cite{durfee2006long}, but wavefront aberrations in particular remain a stubborn source of error \cite{Louchet2011,karcher2018,Clade2019}.

Numerous approaches have been adopted to characterize the influence of wavefront aberrations on an atom interferometer. These include finding analytical expressions for specific aberrations and calculating their effects on the atoms \cite{Cervantes2024,mouelle2026wavefront}, fitting Zernicke polynomials to the wavefronts and calculating their effects \cite{Louchet2011,schkolnik2015,karcher2018,pagot2025} and using a deformable mirror to correct aberrations \cite{Trimeche2017}. There have been attempts to measure the optical aberrations directly by manipulating the temperature of the cloud \cite{cheng2014,Zhang2021}, displacing the location of a BEC \cite{gaudout2025probing} and changing the laser beam size \cite{zhou2016}, intensity and phase \cite{Bade2018}, and wavefront curvature \cite{junca2026wavefront}. For the most part, the aberrations investigated are relatively minor, due mostly to imperfect optical elements or intrinsic parameters of Gaussian wavefronts such as the Gouy phase, rendering them less applicable to situations involving large aberrations. 

Here, we present a simulation characterizing the effects of a large asymmetric wavefront aberration on the interferometer phase, and compare to our experimental measurements. The counter-propagating laser beams in our LPAI drive Raman transitions in the atoms and, through the recoil momentum, split and recombine the atomic wavefunctions. These laser beams are partly obscured by a source-mass located near the atoms \cite{sabulsky2019,LaniganThesis}. We find that the diffraction of the light due to this mass produces two distinct contributions to the total interferometer phase, correlated with the positions of the source-mass and the atom cloud. The first is directly due to the phase shift of the light, while the second is through the modified light shift of the Raman resonance. These simulated results are comparable with the systematic errors observed in our LPAI. Our findings are particularly relevant for near-surface experiments where the light-pulse can inadvertently interact with surfaces, such as atom chip or grating atom-trap setups~\cite{Abend2016_atomChipGravimeter, Lachmann2021Short, Lee2022Short}.

In Sec.~\ref{sec:experimentalSetup}, we summarize our experimental setup and identify the systematic interferometer phase shift due to diffraction. In Sec.~\ref{sec:Simulations}, we describe our simulation to understand the impact of the wavefront aberration on the interferometer phase. In Sec.~\ref{sec:comparison} we compare the simulated results with experiment. 

\section{Experimental setup} \label{sec:experimentalSetup}
Our experiment was designed to measure the chameleon field, a hypothetical dark energy candidate that `hides' in plain sight like the eponymous chameleon, suppressed in regions of high matter density but having some non-zero value otherwise. This property allows it to drive the accelerating expansion of the universe in the vacuum of space whilst having no effect near Earth \cite{khoury2004}. Atom interferometers provide a way to search for such a force because the extremely low-density atom cloud does not screen the chameleon field significantly, whereas a solid test mass does~\cite{burrage2015}. The test mass is moved between two positions and the corresponding interferometer phase shift of the LPAI is measured to determine the change in acceleration due to this dark energy field. Over the past decade, LPAI experiments have found no such acceleration, progressively reducing the uncertainty to \qty{6.2}{\nano \metre \per \square \second}~\cite{hamilton2015chameleon,sabulsky2019, panda2024}. An experiment using a levitated force sensor has also ruled out a key parameter space in the chameleon screening theory \cite{Yin2022}. Despite these constraints on chameleon screening, there are still cosmological hints that dark energy scalar fields may exist~\cite{gu2025dynamical,abbott2026dark}.\\

	\begin{figure}[t]
		\centering
		\includegraphics[width=1.0\linewidth]{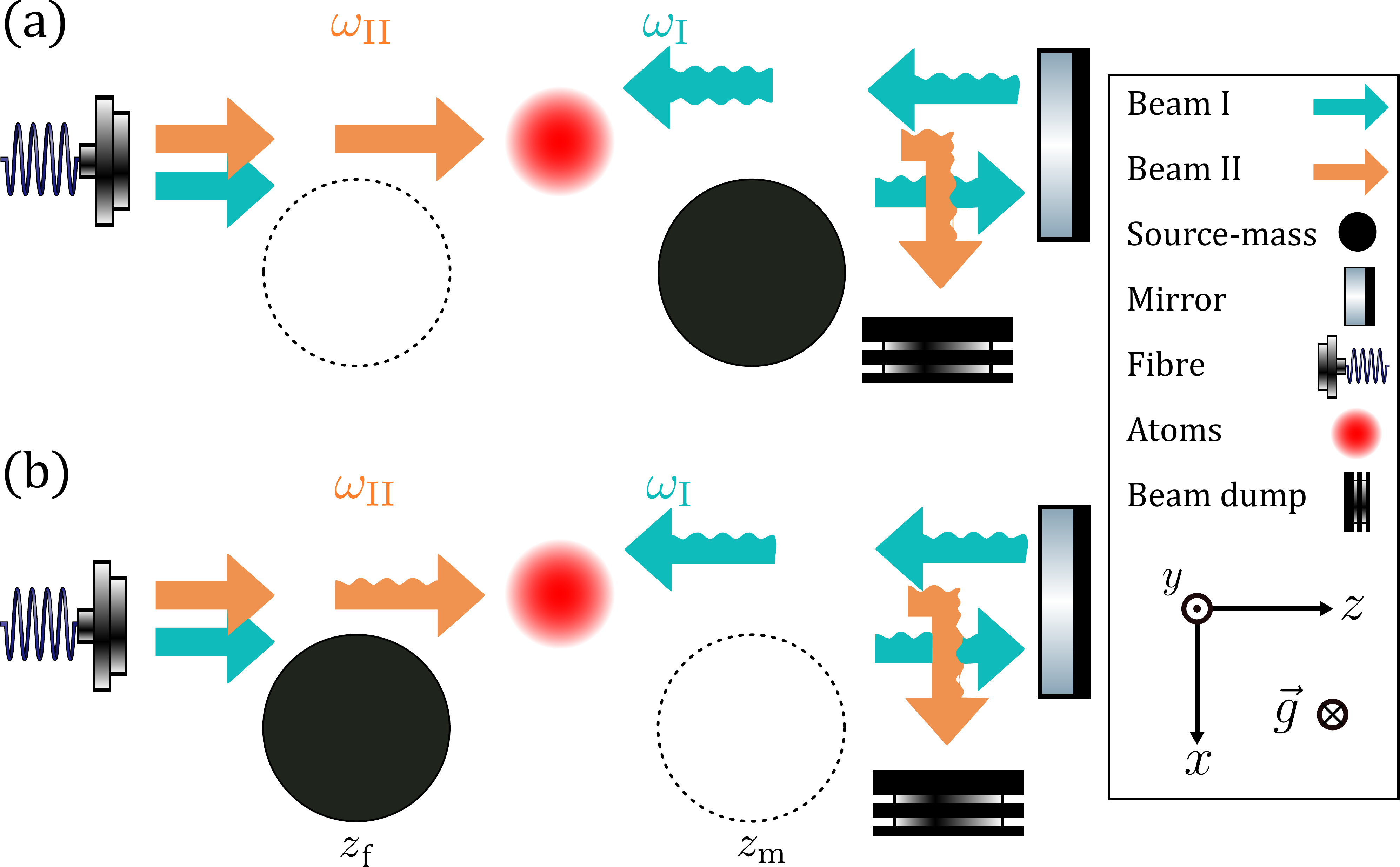}
		\caption{The atoms interact with laser beams of frequency $\omega_{\textrm{II}}$ travelling to the right (orange) and $\omega_{\textrm{I}}$ to the left (cyan). Beams are overlapped but shown displaced for clarity. (a) Test-mass at position $z_\text{m}$ diffracts beam I twice, as shown by wavy arrows. (b) Test-mass at position $z_\text{f}$ diffracts both beams once.}
		\label{fig:ball-sides}
	\end{figure}

Our LPAI, shown in Fig.~\ref{fig:ball-sides}, uses optical Raman transitions between the hyperfine ground states of $^{87}\mathrm{Rb}$ to make a horizontal Mach–Zehnder interferometer close to the movable test mass~\cite{Note:ExperimentalSetup}. The incident 780 nm light is a well-collimated Gaussian beam made up of two frequencies, shown in orange and cyan. The phase of each component is approximately uniform across any transverse plane. The test mass is an aluminium ball of radius $\qty{19.6\pm0.1}{\milli\meter}$ whose surface is blackened with Alion MH2200 paint. Where this obstructs the light beam, we have measured that there is $ <0.5\%$ reflection, but the beam is diffracted. When the source mass is moved along the optical axis between the two positions, $z_\text{f}$ and $z_\text{m}$, the  diffraction pattern changes. This causes the phase of the interferometer fringe to shift, resulting in a systematic error in the dark energy measurement. Although the extent of the atomic cloud averages over wavelength-scale variations, we show that the net effect on the interferometer phase from this diffraction pattern is not negligible.

\section{Simulations}
\label{sec:Simulations}
\begin{figure*}[t!] 
    \centering
    \includegraphics[width = 0.85\textwidth]{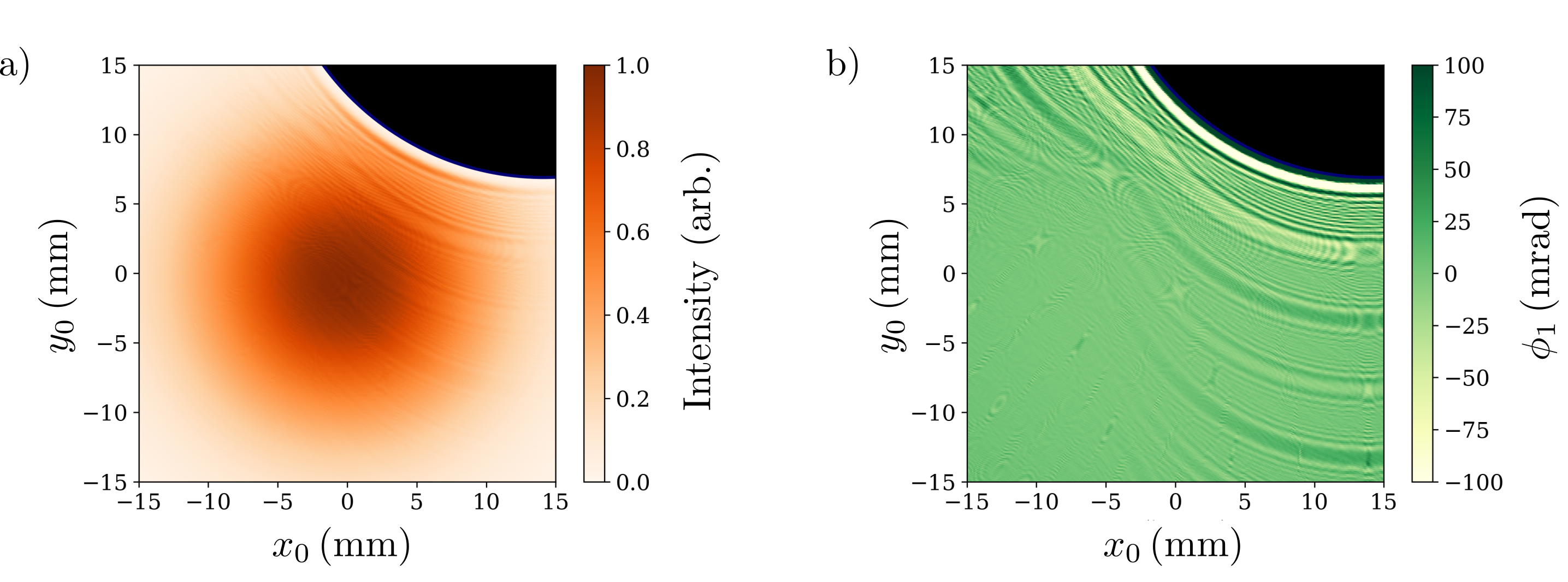}
    
    \caption{Simulation of the diffracted laser beam I in the $x$-$y$ plane centered on the atomic cloud with the test mass positioned at $z_{\textrm{f}}$. The $e^{-2}$ intensity radius of the incident beam is \qty{15.6}{\milli \meter}. (a) Intensity map.  (b) Phase map, relative to the ideal phase $\mathbf{k} \cdot \mathbf{z}$.}
    \label{fig:PhaseAndIntensityMaps}
\end{figure*}
\subsection{Diffraction of an obstructed Gaussian beam}

We have made detailed simulations to quantify the effect of diffraction by the test mass on the optical phase and intensity distributions and hence to determine the interferometer phase shifts they produce. For beam I, we include the complete retro-reflected path, whereas beam II is propagated only from the fibre to the atoms (see Fig. \ref{fig:ball-sides}). We then combine the fields of beams I and  II at the site of the atoms to calculate the interferometer phase shift resulting from the diffraction. This is done for each of the test mass positions. 

Taking the optical axis to be the $z$-axis, the complex electric field $\tilde{E}(x,y;z)$ on the plane $z$ is related to the field $\tilde{E}(\xi,\eta;0)$ on the plane $z=0$ by the Rayleigh–Sommerfeld integral 
\begin{equation}
    \tilde{E}(x,y;z) = \iint \bigg(ik-\frac{1}{r}\bigg)\,\frac{z}{r}\,\frac{e^{ikr}}{2\pi r}\:\tilde{E}(\xi,\eta;0)\;d\xi \, d \eta,
    \label{eqn:RSinegral}
\end{equation}
where $k=2\pi/\lambda$ is the wave number of the light and $r=\sqrt{(\xi-x)^2+(\eta-y)^2+z^2}$ is the distance between a point $\{x,y\}$ in the  plane $z$ and a point $\{\xi,\eta\}$ in the plane $z=0$. 

This integral is a rigorous solution of the Helmholtz equation for the light field. It simplifies to the Fraunhofer integral in the far field and to the Fresnel integral for paraxial near fields, but neither approximation is valid in our case. With a length scale $a\approx15$ mm set by the $e^{-2}-$intensity diameter, wavelength $\lambda \approx 780$ nm and propagation distance $L\approx22$ mm, the Fresnel number, $F=a^2/(\lambda\, L)>400$ is too large for us to use the far-field Fraunhofer integral. Moreover, with $\theta=a/L$, $F\theta^2/4\approx 1500$ is too large to use the paraxial approximation to perform the near-field Fresnel integral.

We simulated the diffraction using Diffractio \cite{Sanchez2024}, an open-source Python package, with the integral in Eq. \ref{eqn:RSinegral} represented in its discrete convolution form \cite{Shen2006}, 
 \begin{equation}
 \begin{split}
    \tilde{E}(x_m,y_n;z)= \sum_{i=1}^{N} \sum_{j=1}^{N} \;&\tilde{E}(\xi_i,\eta_j; 0) \; \times \\
    &g(x_m -\xi_i,y_n-\eta_j,z)\; \Delta\xi \; \Delta\eta
     \end{split}
    \label{eqn:RSdescretConvolution}
\end{equation}
where $\{\xi_i,\eta_j\}$ are the coordinates of points on the source plane, which forms an  $N\times N$ grid of an equidistance $\Delta\xi=\Delta\eta$, and the convolution kernel, $g(x,y,z)$, is
\begin{equation}
    g(x,y; z)=\bigg(ik-\frac{1} {R}\bigg) \frac{z}{R}\frac{e^{ikR}}{2\pi R},
    \label{eqn:kernal}
\end{equation}
where $R=\sqrt{x^2+y^2+z^2}$.

Calculating $M\times M$ points $\{x_m,y_n\}$ on the observation plane by directly evaluating the convolution in Eq. \ref{eqn:RSdescretConvolution} has $O(M^2\times N^2)$ computational complexity. In the special case M=N, this computational complexity of $O(N^4)$ can be greatly reduced to $O(N^2\,\log N)$ using the Fast-Fourier-Transform ~\cite{Shen2006}. Even with this improvement, having limited computational resources, we were still unable to achieve the resolution we desired, so we devised a method to distribute the calculations across computational nodes by partitioning the field in the source plane, $\tilde{E}(\xi_i,\eta_j,0)$, into groups that could then be evaluated in parallel, reducing the complexity per node while maintaining high resolution. We describe our technique in more detail in Appendix B.

As an example, with the test mass at $z_{\textrm{f}}$, Fig.~\ref{fig:PhaseAndIntensityMaps} shows maps of the intensity and phase of beam I in the region where the atoms interact with the light. One sees that there are significant aberrations of the optical phase and intensity here.

\begin{figure*}[t!] 
    \centering
    \includegraphics[width = 0.85\textwidth]{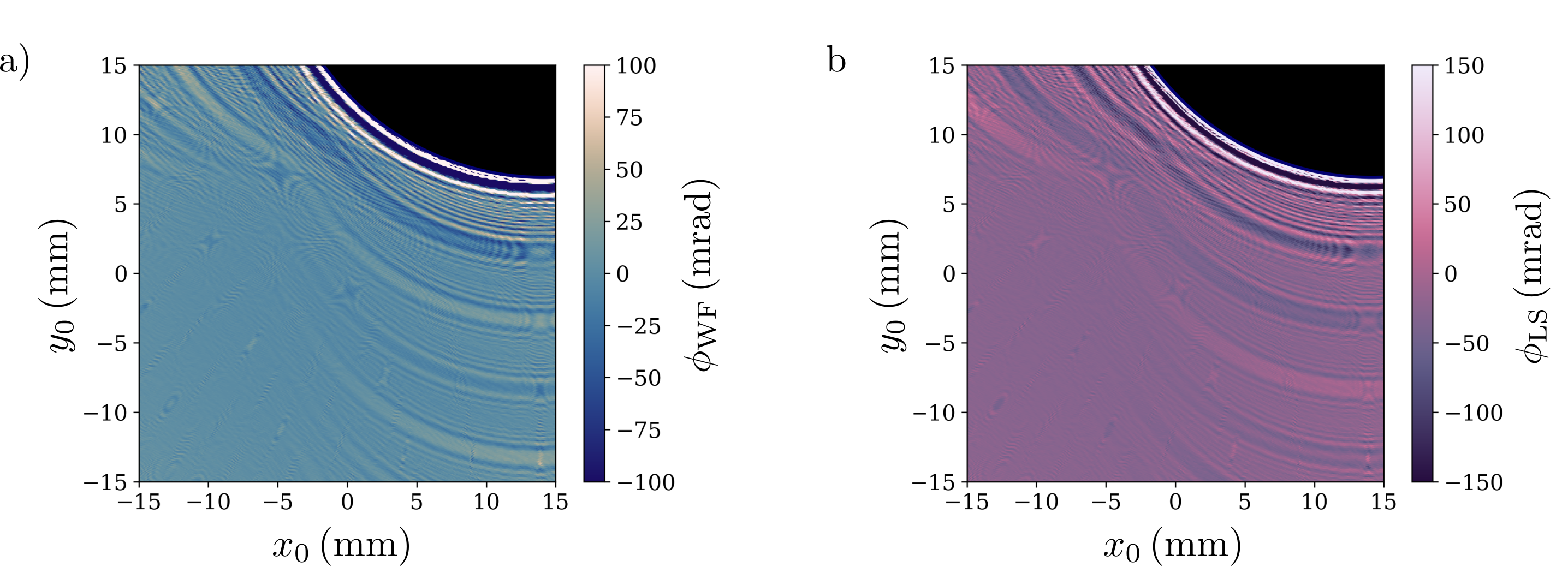}
    
    \caption{Phase shift maps with the test mass at $z_{\textrm{f}}$. (a) Phase difference, $\phi_{\textrm{WF}}$, of the two light fields relative to the ideal phase $\mathbf{k}\cdot\mathbf{z}$.  (b) Light-shift-induced phase shift $\phi_{\textrm{LS}}$. }
    \label{fig:PhaseAndLightShiftMaps}
\end{figure*}

\subsection{Diffraction induced systematic phase shifts in an atom interferometer}
When the atom is excited by absorbing a photon from beam I and emitting into beam II, the atomic wavefunction experiences a phase shift that is the difference between the phases of the two light fields, $\varphi_\mathrm{I}$ and $\varphi_\mathrm{II}$:
\begin{equation}
    \phi_{\textrm{WF}} = \varphi_\mathrm{I}(x,y;z)-\varphi_\mathrm{II}(x,y;z)\,.
\end{equation}
 This phase shift has the opposite sign for the reverse transition. Our interferometer uses three pulses, ($\pi/2$, $\pi$, $\pi/2$), so these phase shifts generate an interferometer phase of 
\begin{equation}
    \Phi_{\textrm{WF}}=\phi_{\textrm{WF},1}-2\phi_{\textrm{WF},2}+\phi_{\textrm{WF},3}\,.
    \label{eq:PhiF}
\end{equation}
Because the atoms are moving, each term in Eq. \ref{eq:PhiF} has to be evaluated at a different position, hence the subscripts $1, 2, 3$. Fig.~\ref{fig:PhaseAndLightShiftMaps}(a) shows the map of $ \phi_{\textrm{WF}}$ which we used to determine the interferometer phase when the ball is at position $z_{\textrm{f}}$.

The Raman transitions can induce a further phase shift if the frequency difference of the light beams, $\omega_{\textrm{I}}-\omega_{\textrm{II}}$, is not equal to the resonant frequency of the atom. We set $\omega_{\textrm{I}}-\omega_{\textrm{II}}$ equal to the unperturbed hyperfine transition frequency, and we choose the intensity ratio of the two laser beams to ensure that there is no light shift of the transition frequency. However, the diffraction by the ball upsets the intensity ratio, leading to a light shift and hence to a further phase shift of the interferometer.

When there is a $\pi/2$ pulse, the part of the wavefunction that does not change internal state acquires an extra phase due to the light shift, $\delta$. Since $\delta\ll\Omega$, where $\Omega$ is the Rabi frequency of the Raman transition, this phase is well approximated by  \cite{weiss1994, Ramsey1950}
\begin{equation}
    \phi_{\textrm{LS}} = \frac{\delta(x,y;z)}{\Omega(x,y;z)}.
    \label{eq:diff-ls}
\end{equation}
When there is a $\pi$ pulse, the light shift does not (with this same approximation) induce any extra phase shift. Thus the light shifts of our ($\pi/2, \pi, \pi/2$) interferometer make a net contribution to the  phase of the interferometer fringe of 
\begin{equation}
    \Phi_{\textrm{LS}}=\phi_{\textrm{LS},3}-\phi_{\textrm{LS},1}\,,
\end{equation}
where the subscripts indicate that the light shift phases must be evaluated at the positions of the atoms during the third and first laser pulses.

We calculate the (angular frequency) light shift of the $^{87}$Rb ground-state hyperfine transition using the formula ~\cite{peng2023thesis}
\begin{equation}
    \frac{\delta}{2\pi\cdot\textrm{kHz}} = 0.274\,( I_\mathrm{I} + I^\prime_\mathrm{I}) - 0.160 \,I_\mathrm{II},
\end{equation}
where $I_\mathrm{I}$ and $I^\prime_\mathrm{I}$ are the incident and reflected intensities of beam I and $I_\mathrm{II}$ is the intensity of beam II (all in $\mathrm{W/m^2}$)\footnote{The laser beams have peak intensity $I^\prime_\mathrm{I}=I_\mathrm{I} = 283\,\mathrm{W/m^2}$ and $I_\mathrm{II} = 976\,\mathrm{W/m^2}$. They are red-detuned from the intermediate $5P_{3/2}$ state by $1.13\,$ GHz.}. In the experiment, we choose $I_\mathrm{I}=0.28I_\mathrm{II}$ so that the light shift vanishes, assuming $I^\prime_\mathrm{I}=I_\mathrm{I}$, except where this ratio is disturbed by the diffraction. For the Rabi frequency, we take
\begin{equation}
    \frac{\Omega}{2\pi\cdot \textrm{kHz}} = 0.224\, \sqrt{I^\prime_\mathrm{I} \, I_\mathrm{II}^{\phantom{\prime}}}\,.
\end{equation}

The phase of the interferometer fringe observed in the experiment is an average over the whole atom cloud, whose centre of mass falls under gravity on a trajectory near the test mass and whose constituent atoms have a thermal velocity distribution. To simulate this numerically, we generate $10^5$ atoms, whose initial positions ($x,y,z$) are  sampled randomly from a 3D-Gaussian distribution
\begin{equation}
    f(x,y,z)=\tfrac{1}{(2\pi\sigma^2)^{3/2}}e^{-[{(x-x_0)^2+(y-y_0)^2+(z-z_0)^2}]/({2 \sigma^2})},
\label{eqn:Gaussian}
\end{equation}
where the initial width of the cloud $\sigma=\qty{1}{mm}$ and the initial cloud center ($x_0,y_0,z_0$) are set to match the experiment.  Each atom is also  assigned an initial velocity $(v_x, v_y, v_z)$, randomly sampled from a 3D Maxwell-Boltzmann distribution whose temperature is {$\qty{10}{\micro\kelvin}$. An upwards velocity of \qty{0.36}{\meter\per\second} is added to the initial vertical velocity $v_y$ to match the launch velocity in our atomic fountain, which falls freely under gravity. Atoms that hit the ball or are shadowed by it are excluded as they do not contribute to the interferometer fringe.  We calculate the diffraction-induced systematic error of our interferometer phase
\begin{equation}
    \Delta\Phi= \langle\Phi_\textrm{WF}+\Phi_\textrm{LS}\rangle_{z_\textrm{m}}-\langle\Phi_\textrm{WF}+\Phi_\textrm{LS}\rangle_{z_\textrm{f}},
\label{eqn:systematicDiffractionPhase}
\end{equation}
where $\langle\,\rangle$ denotes the ensemble average over all the trajectories of atoms and the subscripts refer to the two positions of the test mass. We find that the maps of $\phi_{\textrm{WF}}$ and $\phi_{\textrm{LS}}$ change very little along z, so the trajectory simulation uses the light field calculated in the single plane $z=z_0$ for all values of $z$.

\begin{figure}
    \centering
    \includegraphics[width=1.0\linewidth]{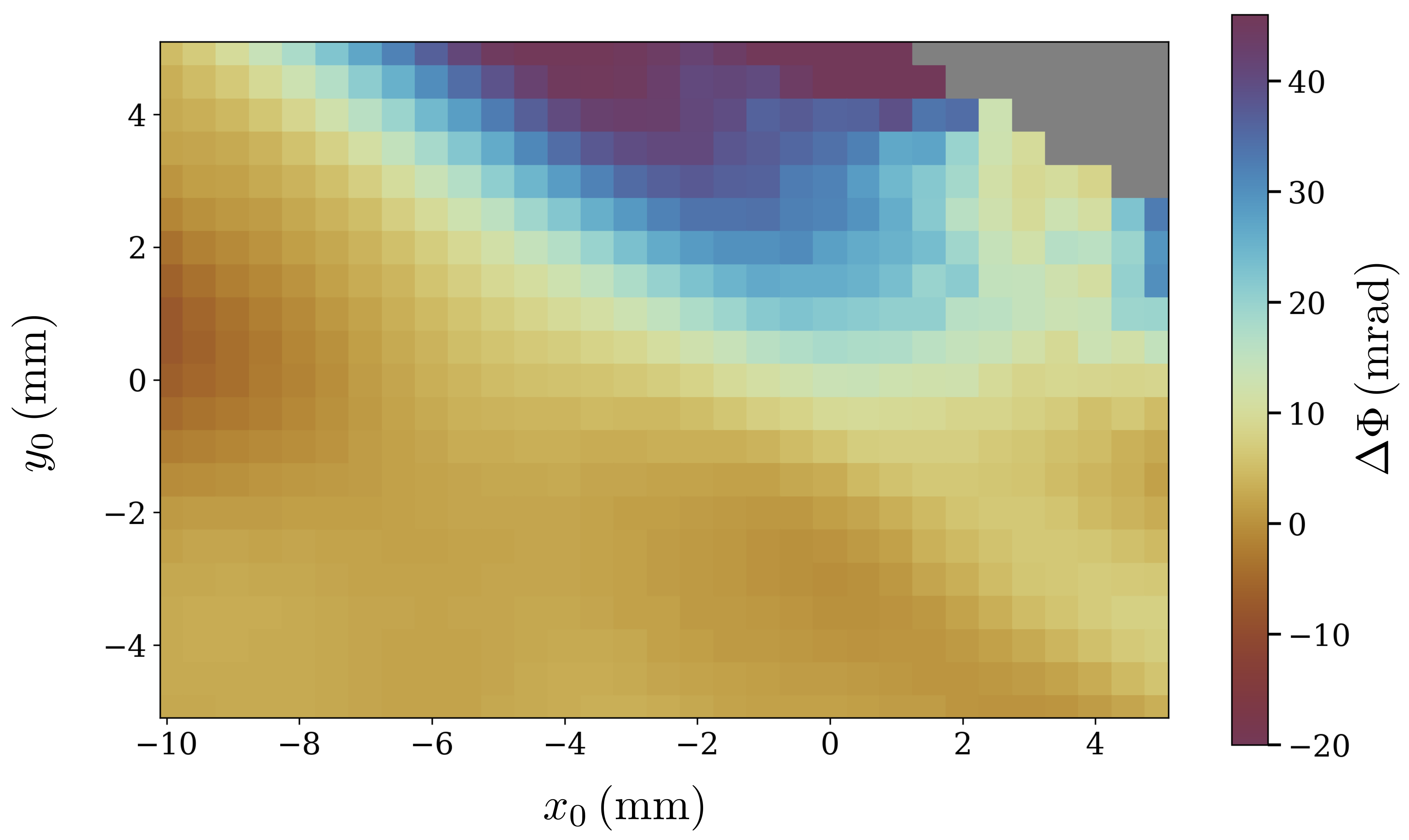}
    \caption{Dependence of $\Delta\Phi$ (see Eq.~\ref{eqn:systematicDiffractionPhase}) on initial position $(x_0,y_0)$ (see Eq~.\ref{eqn:Gaussian}), with atom parameters given in the text. Grey areas show where more than half the atoms hit the ball. }
    \label{fig:phase-over-position}
\end{figure}

Figure ~\ref{fig:phase-over-position} shows the values of $\Delta\Phi$ calculated for a range of the initial center positions $(x_0,y_0)$ of the cloud. This shows that the systematic error in the interferometer phase depends strongly on how closely the atoms approach the test mass.
\section{Comparison with experiment}
\label{sec:comparison}
So far, we have seen how an interferometer fringe shift is generated by a change in the diffraction pattern of the light when the ball is moved and the atoms are launched from a fixed position ($x_0, y_0$). In the experiment, the movement of the ball also interferes with the cooling and trapping beams that prepare the atom cloud, and causes a movement, $(\Delta x_0, \Delta y_0)$, of its initial position. That contributes its own phase shift, and would do so even if the diffraction pattern did not change, because the launch from a different position probes a different part of the pattern.  In a first experiment, we measured  $(\Delta x_0, \Delta y_0) = (-0.2,0.4)$\,\si{\milli\meter} an uncertainty \qty{0.2}{\milli\meter}. 

Fig.~\ref{fig:trimmed_graphs} shows the results of that first experiment. Averaging over 452 measurements, we determined a phase shift of $\Delta\Phi_\textrm{exp}=$ \qty{14.8 \pm 4.4}{\milli\radian} when the ball was moved between the two positions. This non-zero result could have indicated the presence of a dark energy field, however, the calculated fringe shift, including the effect of the shifting initial position, is $\qty{14.3 \pm 0.3}{\milli\radian}$. Given the agreement between these two, we conclude that we have understood the cause of the phase shift, and it is simply due to the diffraction of the laser beams and to the movement of the initial atom cloud position.

\begin{figure}
    \centering
        \includegraphics[width=0.8\linewidth]{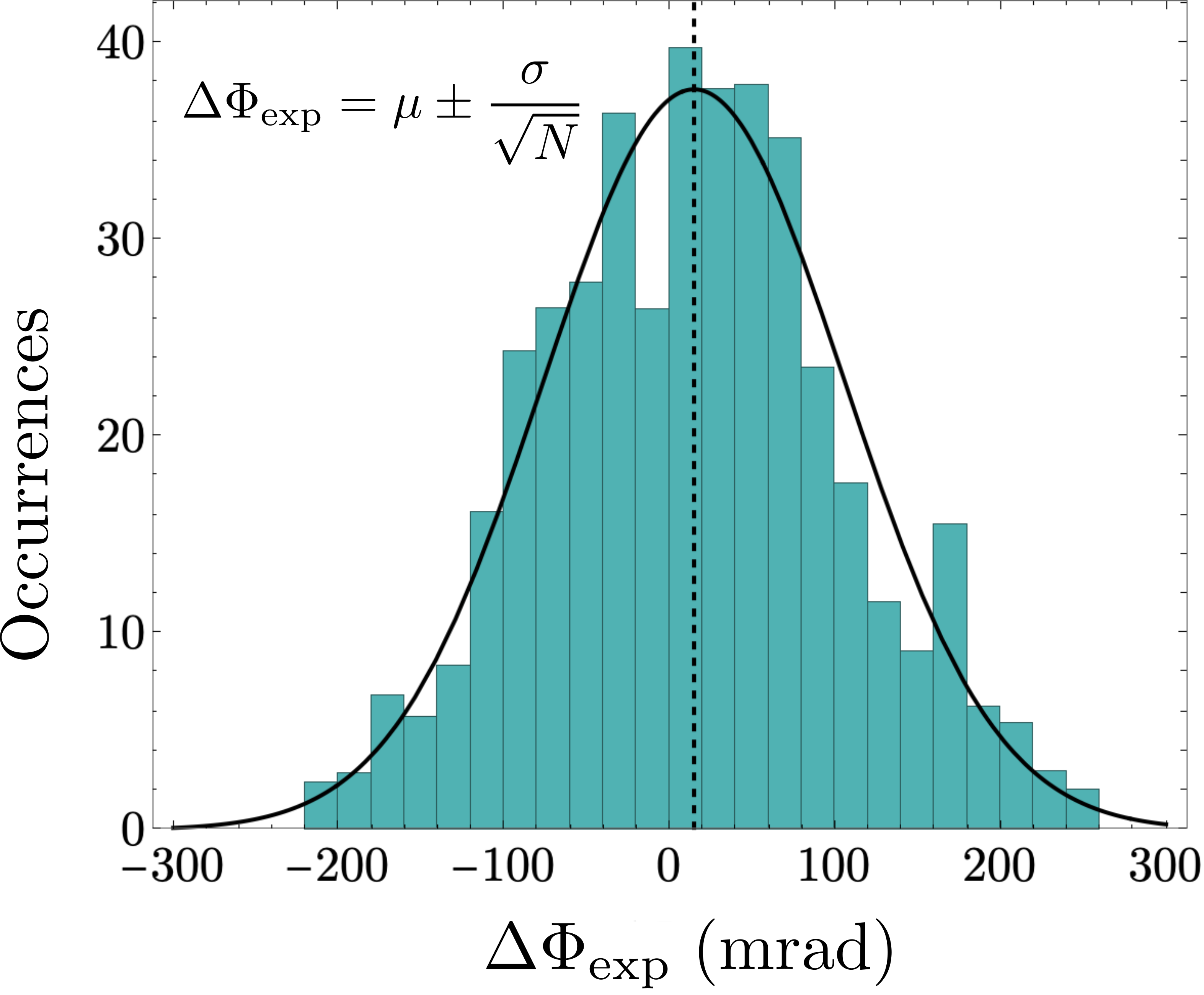}
    \caption{Change of interferometer phase when the ball is moved between the two positions. The 452 measurements give a mean and standard error of $\Delta\Phi_\textrm{exp}=$ \qty{14.8 \pm 4.4}{\milli\radian}. This non-zero difference is due to both the change in the diffraction pattern and the movement of the initial cloud position. The curve shows the corresponding normal distribution.}
    \label{fig:trimmed_graphs}
\end{figure}

In order to test this further, we blocked the part of the incident beam that would otherwise impinge on the ball, so that the interference pattern was the same for both ball positions. The cooling and trapping beams were still affected by the ball movement, leading to a change in the cloud position of $(\Delta x_0, \Delta y_0) = (0,0.5)$\,mm. In this configuration, we calculate that the corresponding interferometer phase shift will be $\qty{9.1 \pm 0.6}{\milli\radian}$. The experiment, averaged over 576 measurements shown in Fig.~\ref{fig:trimmed_graphs2}, gave  $\Delta \Phi_\mathrm{exp} = \qty{8.6 \pm 4.4}{\milli\radian}$. This confirms that we have a good understanding of the unwanted phase shifts and shows that it is important to have good control over the initial position of the cloud when the light field is not homogeneous.
  
\begin{figure}
    \centering
        \includegraphics[width=0.8\linewidth]{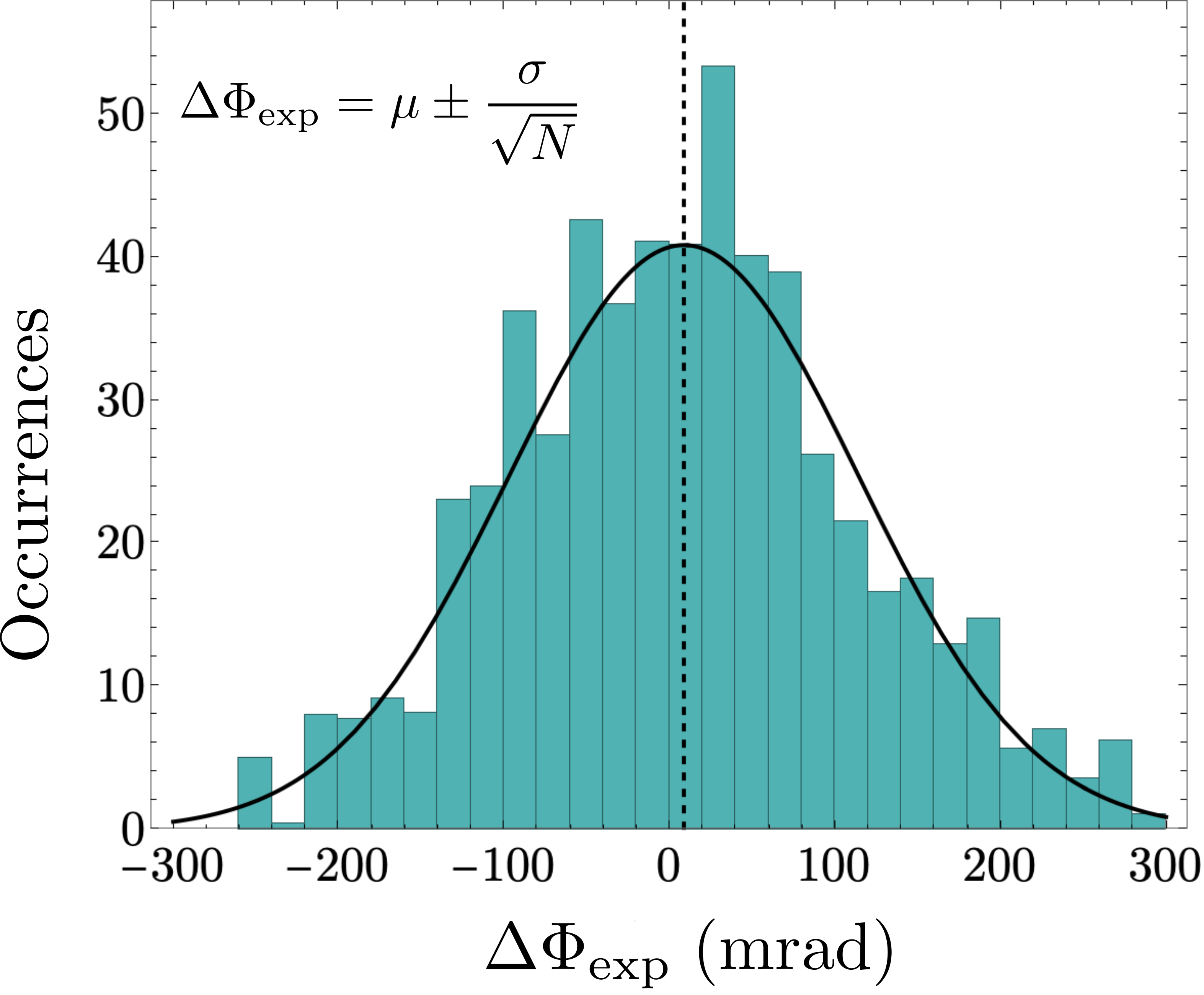}
    \caption{Change of interferometer phase when the ball is
moved between the two positions. In this case, the change is due only to the movement in the initial position of the atoms.  The 576 measurements give $\Delta\Phi_\textrm{exp}=$ \qty{8.6 \pm 4.4}{\milli\radian}, and the curve shows the corresponding normal distribution.}
    \label{fig:trimmed_graphs2}
\end{figure}

\section{conclusion}
We have demonstrated a numerical method to calculate the diffraction of a large light beam (\qty{15.6}{\milli\meter} $e^{-2}$ intensity radius) in the non-paraxial near-field regime,  where the wavefront aberration lacks the essential symmetry to make an expansion using the Zernike polynomials. This calculation has shown that the diffraction of the Raman beams is responsible for the non-zero result of our most recent attempt to detect a dark energy field. We have also shown that a similar systematic error can be produced, even when the diffraction pattern does not change when the test mass is moved, if the inhomogeneity of the light is combined with a small change in the position of the atom cloud. 

If it were possible to change the time $T$, between the laser pulses without changing the trajectory of the atoms, it would be straightforward in experiments of this sort - e.g. measuring gravity \cite{hamilton2015chameleon,jaffe2017testing,sabulsky2019} or the blackbody radiation force \cite{haslinger2018attractive} - to distinguish the phase of interest from the systematic error phase we have discussed here. The former is proportional to $T^2$, while the latter is independent of $T$. For this reason, it may well be preferable to hold the atoms still, for example in a lattice \cite{panda2024}. 

Our work provides a framework to estimate diffraction-induced systematic errors in future ultra-precise atom interferometers, such as hybridized inertial navigation systems \cite{Cheiney2018,Templier2022}, gravitational wave detectors \cite{Canuel2018,canuel2020elgar,Badurina2020Short,zhan2020zaiga, Abe2021Short} and long baseline interferometers searching for screened scalar fields \cite{banks2026searching}. In calculating the effects of aberrations in the long baseline interferometers, our approach would be complementary to what has already been done for Gaussian beams \cite{pagot2026rejection, mouelle2026wavefront}. 

\section{Acknowledgements}

We acknowledge computational resources and support provided by the Imperial College Research Computing Service (http://doi.org/10.14469/hpc/2232). We thank the UK Science and Technology Research Council (STFC) for funding through grants ST/W006316/1 and ST/V00428X/1.

\bibliography{references, paperSpecificReferences}



\appendix*

\section{\phantom{Method}}
\textbf{A. Method} 

We prepare an optical molasses of $^{87}$Rb atoms, launch them using the moving molasses technique,  cool them to \qty{10}{\micro\kelvin} using polarization gradient cooling, then optically pump them into the $\ket{5S_{1/2},F=1}$ hyperfine ground state distributed across the three magnetic sublevels. We then perform the state preparation sequence outlined in~\cite{peng2023thesis} and~\cite{peng2025}, resulting in $\approx 10^6$ $^{\text{87}}$Rb atoms in the magnetically insensitive $\ket{F=1, m_F=0}$ sublevel. Throughout state selection and the interferometer sequence, the degeneracy of the $m_F$ sublevels is lifted by application of a magnetic field along the optical axis of the laser beams I and II.

We make a three-pulse $\frac{\pi}{2}\text{-}\pi\text{-}\frac{\pi}{2}$ Mach-Zehnder interferometer, using Raman transitions to drive the atoms between the two ground hyperfine states $\ket{F=1}$ and $\ket{F=2}$. The counter-propagating laser beams that drive the transitions have a horizontal optical axis, and the pulses are separated in time by $T=33$ ms. Both beams are generated by a $\mu$Quans laser system and emerge from a single fibre with orthogonal linear polarizations before passing through a quarter-wave-plate (QWP) to make the polarizations $\sigma^-$ for the $\omega_{\textrm{I}}$  beam and $\sigma^+$ for the $\omega_{\textrm{II}}$ beam. After propagating through the chamber and through another QWP to become linearly polarized again, the beams hit a polarizing beam splitter (PBS) that deflects the  $\omega_{\textrm{II}}$ beam into a dump but transmits the $\omega_{\textrm{I}}$ beam. This is retro-reflected by a mirror, then passes back through the PBS and QWP. This setup provides the light needed to drive the $\sigma^+/\sigma^+$ Raman transition in the atoms. Since the $\omega_{\textrm{II}}$ is dumped by the beam splitter, there are no $\sigma^-/\sigma^-$ Raman transitions. 

After the three laser light pulses, the fraction of atoms in the state $\ket{F=2}$ is \cite{Kasevich1992} 
\begin{equation}
    P_2 = B-C \cos ( (\vec{k_{\textrm{I}}}+\vec{k_{\textrm{II}}}) \cdot \vec{a}\, T^2+\phi)
    \label{eq:interferometer}
\end{equation}
where $B$ is the background (ideally $1/2$), $C$ is the contrast (ideally 1), $\vec{k_{\textrm{I}}} $ and $\vec{k_{\textrm{II}}}$ are the  wave vectors of the two light beams, $\vec{a}$ is the acceleration of the retro-reflecting mirror relative to the freely falling atoms and $\phi$ is any additional phase, such as the two discussed in this work. The idea of the experiment is to change (ideally reverse) the acceleration of the atoms toward a test mass (the ball) by moving it between two positions, while keeping $\phi$ constant. The fringe shift is then a measure of the acceleration towards the ball. The problem we are addressing here is the unwanted change in $\phi$ produced by the movement of the test mass.

In the experiment, we put the ball in one position and fit the interferometer fringe to determine its phase, then repeat with the ball in the other position. That gives us the phase difference between the two, $\Delta\Phi_\textrm{exp}$. Repeating this many times allowed us to build up a histogram of the phase differences. Occasionally, one varies wildly from the mean because of a disturbance in the laboratory. We discard these results, which amount to approximately 2\% of the data. From the remaining measurements we determine a mean and standard error for the phase difference. For the particular set of 465 measurements in Fig.~\ref{fig:trimmed_graphs} we found a mean of $\Delta\Phi_\textrm{exp}=$ \qty{14.8 \pm 4.4}{\milli\radian}. Previous work has quantified the systematic errors for this set up~\cite{sabulsky2019}, estimating that the effects of Newtonian gravity, stray electric fields and magnetic field gradients produce an upper limit of \qty{0.4}{\milli\radian}, significantly smaller than the shift we have measured. We attribute our non-zero result to the change in $\phi$ that comes from changing the diffraction pattern of the laser light when the ball is moved. \\

\textbf{B. Improving the efficiency of the Fourier transforms}

In order to calculate the wavefront $\tilde{E}(x_m,y_n,z)$ through Eq.~\ref{eqn:RSinegral}, we used \textit{Diffractio}~\cite{Sanchez2024}, an open-source Python package that employs the FFT approach from Ref.~\cite{Shen2006}. A high $N\times N$ density is required in the source plane to produce accurate results for the $M\times M$ points in the observation plane. The original implementation has two limitations: 1)  The FFT used to calculate Eq.~\ref{eqn:RSinegral} is restricted to the special case $M=N$, which wastes computational effort producing unnecessarily high resolution in the observation plane, where finer variations are averaged out over the size of the atom cloud. 2) With one computational node, the resolution in the source plane is limited by the available RAM because the computational complexity with $M=N$ grows as $O(N^2\,\log N)$. \\
 
These two problems motivated us to adapt the original FFT approach. We firstly specify $M=1024$ for the $M\times M$ grid $\{x_m,y_n\}$ on our observation plane. Secondly, we decide a resolution factor, $A=3000$, for the source plane such that we sample the source plane $\{\xi_i,\eta_j\}$ on a larger N-by-N array with $N=A*M$. Then we partition the terms in the Eq.~\ref{eqn:RSinegral} into $A^2$ groups as below,
\begin{equation}
    \begin{split}
    \tilde{E}(& x_m,y_n;z) =\sum_{k=1}^{A^2}\frac{1}{A^2} \bigg\{\sum_{i=1}^{M} \sum_{j=1}^{M} \tilde{E}(\xi_i^{(k)},\eta_j^{(k)},z=0) \;\times \\ 
    & g(x_m-\xi_i^{(k)},y_n-\eta_j^{(k)},z)(A\Delta\xi) \; (A\Delta\eta)\bigg\}.
    \end{split}
    \label{eqn:adaptedFFT}
\end{equation}
In this equation, everything inside the curly brackets is the intermediate field at the observation plane $\tilde{E}_{\textrm{inter}}^{(k)}(x_m,y_n;z)$, which can now be calculated using an FFT, because the sub-grids on the observation plane, $\{\xi^{(k)}_i,\eta^{(k)}_j\}$, have the size $M \times M$, with the lengths $A\,\Delta\xi=A\,\Delta\eta$. An example of M=3, N=6 is illustrated in Fig. \ref{fig:algorithmIllustration}. 

The total computational complexity is now $O(A^2)*O(M^2\,\log M)=O(N^2\,\log M)$. Compared with the original $N^2\,\log N$, this is reduced only by $N^2\,\log A$. However, this division of the task allows it to be distributed over $A^2$ computational nodes, with the RAM requirement for each node being reduced by a factor of $A^2$. In this way we were able to calculate $\tilde{E}(x_m,y_n;z)$ using a modest computing cluster. 

For this work, the most computationally intense task needed $A^2=9,000,000$ calculations of $\tilde{E}_{\textrm{inter}}^{(k)}$, each being represented by a complex-64 number. We distributed these calculations over 3000 computational nodes. On each node, 16 CPU cores (AMD EPYC 7742 or Intel Icelake Xeon Platinum 8358) and 150 Gbyte RAM are requested to evaluate 3000 sub-tasks in parallel, using the standard python library \textit{Joblib}. We found the computation of 3000 subtasks at each node takes less than an hour (excluding the queuing time). Typically, the 3000 nodes can finish the calculations in five days when accounting for queuing time. We note that our  distribution and node configurations are not optimized for the computational time, rather queuing time considerations determine the size of each sub-task. We used CPU parallelization instead of GPU to minimize changes for the \textit{Diffractio} package. The total computational time would be significantly less if \textit{Diffractio} was modified to support GPU parallelization.

\begin{figure*}
    \centering
    \includegraphics[width=\linewidth]{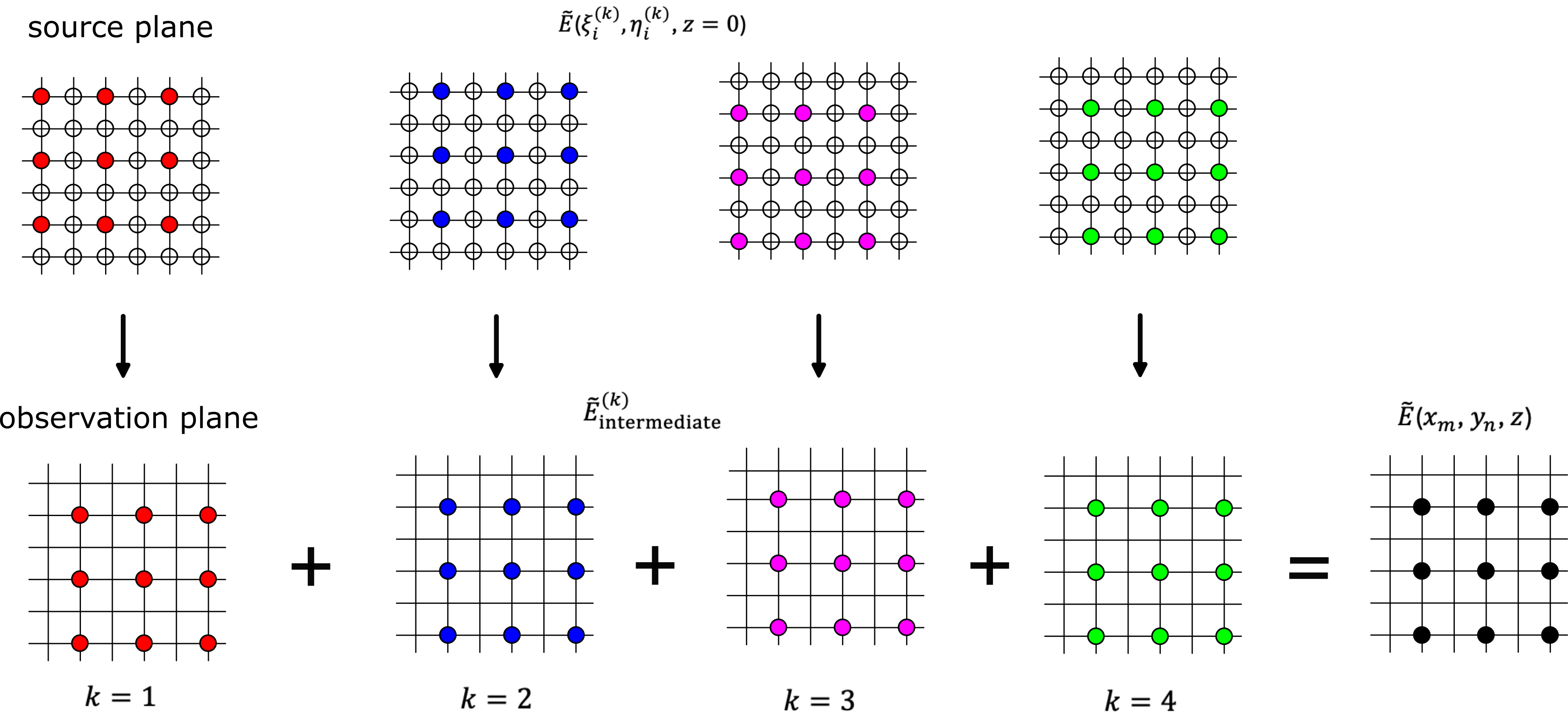}
    \caption{Illustration of the approach used to calculate the Rayleigh-Sommerfeld integral using the FFT. The source plane is sampled on an $N\times N$ grid ($N=6$) and it is divided into $A^2$ ($A=2$) sub grids. The $M\times M$ ($M=3$) source field on each sub-grid yields the corresponding $M\times M$ intermediate field, $\tilde{E}_{\textrm{inter}}^{(k)}$  using FFT to calculate the Rayleigh-Sommerfeld integral. The sum of all the intermediate fields ($k=1\cdots 4$) gives the final field at the observation plane.}
    \label{fig:algorithmIllustration}
\end{figure*}

\newpage
\textbf{Supplementary Material:}
\textbf{ Changes to Diffractio}

We used \textit{Diffractio} version:0.2.3, updated on 2023-11-21 for this work. Here we outline the changes we made to the package.

Our calculations involving a Gaussian beam use the function \textit{gauss\_beam}(), defined in \textit{scalar\_sources\_XY.py}. For our use the original function needed correction. In this function, the radius of curvature was defined with $R\_x$ and $R\_y=10^{13}$ nm at $z_0=0$. This treatment gives sufficiently small wavefront curvature phase for a small laser beam. However, it is not accurate enough for our beam of radius $r=15.6$mm and $\lambda=\qty{780}{nm}$
 at $z_0=0$, which was chosen to be the location of our collimator. 
 
 More specifically, the wavefront curvature of a Gaussian beam is determined by 
$k r^2/2R(z)$, where $k=2\pi/\lambda$ is the wave number of the light, $r$ is transverse distance and $R(z)$ is the radius of curvature at the axial location $z$. The original definition gives $k r^2/2R(z_0)\approx\qty{100\,}{mrad}$ rather than the true value of zero for a Gaussian beam. 

This function is defined for the general case of an elliptical Gaussian beam. However, the Gouy phase and the propagated amplitude are not defined in a way that is consistent with a circular Gaussian beam \cite{arnaud1969gaussian}. 

 To address these issues for our large beam, we defined new variables, $R\_x\_Inverse$ and $R\_y\_Inverse$, and rearranged the equations to achieve a truely zero wavefront curvature at $z_0=0$. In addition, the Gouy phase term and the amplitude term are changed to make them consistent for a circular Gaussian beam \cite{siegman1986lasers}. Also, in order to calculate the field of the observation plane at fixed coordinates following \ref{eqn:adaptedFFT}, we changed the  variables  returned by the method $RS$ in the file $scalar\_field\_XY.py$. 

The original code is marked in blue while our changes are highlighted in red. We note that these modifications are needed as of version 1.0.0 (released on 2025-01-14).

Changes to the definition of Gaussian beam in the \textit{scalar\_sources\_XY.py}:
\begin{lstlisting}
def gauss_beam(self,
               r0,
               w0,
               z0,
               alpha=0 * degrees,
               beta=0 * degrees,
               A=1,
               theta=0. * degrees,
               phi=0 * degrees):
    if isinstance(w0, (float, int, complex)):
        w0 = (w0, w0)

    if isinstance(z0, (float, int, complex)):
        z0 = (z0, z0)

    w0x, w0y = w0
    w0 = sqrt(w0x * w0y)
    x0, y0 = r0
    z0x, z0y = z0
    z0 = sqrt(z0x * z0y)
    k = 2 * np.pi / self.wavelength

    # z_rayleigh_x = k * w0x**2 / 2
    # z_rayleigh_y = k * w0y**2 / 2
    z_rayleigh = k * (w0)**2 / 2
(*@
    \qquad\textcolor{blue}{
    \# phaseGouy\_y = np.arctan2(z0y, z\_rayleigh\_y)}
@*) 
(*@   
    \qquad\textcolor{blue}{
    \# phaseGouy\_x  = np.arctan2(z0x, z\_rayleigh\_x)
    }
@*) 
    (*@
    \textcolor{red}{phaseGouy = np.arctan2(z0, z\_rayleigh)}@*)

    wx = w0x * np.sqrt(1 + (z0x / z_rayleigh)**2)
    wy = w0y * np.sqrt(1 + (z0y / z_rayleigh)**2)

    if z0x == 0:
    (*@ \quad \textcolor{blue}{\# R\_x = 1e13} @*)
    (*@ \quad \textcolor{red}{R\_x\_Inverse = z0x / (z0x**2 + z\_rayleigh**2)} @*)
    else:
    (*@ \quad \textcolor{blue}{\# R\_x = -z0x * (1 + (z\_rayleigh\_x / z0x)**2)} @*)
    (*@ \quad \textcolor{red}{R\_x\_Inverse = z0x / (z0x**2 + z\_rayleigh**2)} @*)

    if z0y == 0:
    (*@ \quad\textcolor{blue}{\# R\_y = 1e13}@*)
    (*@ \quad\textcolor{red}{R\_y\_Inverse = z0y / (z0y**2 + z\_rayleigh**2)}@*)
    else:
        (*@\textcolor{blue}{\# R\_y = -z0y * (1 + (z\_rayleigh\_y / z0y)**2)}@*)
        (*@\textcolor{red}{R\_y\_Inverse = z0y / (z0y**2 + z\_rayleigh**2)}@*)

(*@ \textcolor{blue}{\# amplitude = (A * (w0x / wx) * (w0y / wy) * np.exp(-(self.X * np.cos(alpha) + self.Y * np.sin(alpha) - x0)**2 /(wx**2)) * np.exp(-(-self.X * np.sin(alpha) + self.Y * np.cos(alpha) - y0)**2 /(wy**2)))}@*)

(*@ 
\textcolor{red}{
\quad amplitude = (A * (w0x / wx) * np.exp(-(self.X * np.cos(alpha) + self.Y * np.sin(alpha) - x0)**2 /(wx**2)) * np.exp(-(-self.X * np.sin(alpha) + self.Y * np.cos(alpha) - y0)**2 /(wy**2)))}
@*)

(*@ \textcolor{blue}{\# phase1 = np.exp(1.j * k * (self.X * np.sin(theta) * np.cos(phi) + self.Y * np.sin(theta) *np.sin(phi)))}@*)

(*@ \textcolor{blue}{\# phase2 = np.exp(1j * (k * z0x - phaseGouy\_x + k * ((self.X * np.cos(beta) + self.Y * np.sin(beta))**2) / (2 * R\_x))) * \ np.exp(1j * (k * z0y - phaseGouy\_y + k * ((-self.X * np.sin(beta) + self.Y * np.cos(beta))**2) / (2 * R\_y)))}@*)

(*@ \textcolor{red}{\quad phase2 = np.exp(1j * (k * z0y - phaseGouy)) * \ np.exp(1j * k * self.X**2 * R\_x\_Inverse / 2) * np.exp(1j * k * self.Y**2 * R\_y\_Inverse / 2)}@*)

(*@ \textcolor{blue}{\# self.u = amplitude * phase1 * phase2 }@*)
(*@ \textcolor{red}{\quad self.u = amplitude * phase2}@*)
\end{lstlisting}

Changes to the RS method in the \textit{scalar\_fields\_XY.py}:
\begin{lstlisting}
    def RS(self, z, amplification=(1, 1), n=1,
    new_field=True, matrix=False, xout=None, 
    yout=None, kind='z', verbose=False):
                    ...
      if xout is None:
        u_s = self._RS_(z, n, new_field=new_field,
              out_matrix=True, kind=kind, 
              xout=xout, yout=yout, verbose=verbose)
        else:
          print(self.x[0])
          print("\n")
          u_s = self._RS_(z, n, new_field=new_field,
                out_matrix=True, kind=kind,
(*@ \textcolor{blue}{
            \qquad\qquad\#xout=-xout + self.x[0] - ancho\_x / 2,
            }@*)
(*@ \textcolor{blue}{            
            \qquad\qquad\#yout=-yout + self.y[0] - ancho\_y / 2,
            }@*)
(*@ \textcolor{red}{  
                    \qquad\qquad\qquad\qquad xout=xout,
                    }@*)
(*@ \textcolor{red}{ 
                    \qquad\qquad\qquad\qquad yout=yout,
                    }@*)
                verbose=verbose)
                     ...
\end{lstlisting}

\end{document}